\documentclass[%
aps,
prd,
twocolumn,
superscriptaddress,
preprintnumbers,
nofootinbib,
amsmath,amssymb,
]{revtex4-2}

\usepackage{style}
\usepackage{aas_macros}

\begin{document}
\twocolumngrid
\title{Search for a Gravitational-Wave Background with Gaia DR4 Quasar Epoch Astrometry}

\author{Pedro Bautista Navarro\orcidlink{0009-0008-9454-8822}}
\affiliation{Abdus Salam Center for Theoretical Physics, Imperial College, London, SW7 2AZ, United Kingdom}

\author{Carlo~R.~Contaldi\,\orcidlink{0000-0001-7285-0707}}
\affiliation{Abdus Salam Center for Theoretical Physics, Imperial College, London, SW7 2AZ, United Kingdom}

\author{Giorgio Mentasti\,\orcidlink{0000-0003-1115-9220}}
\affiliation{Universit\'e Paris Cit\'e, CNRS, Astroparticule et Cosmologie, F-75013 Paris, France}

\author{Andrea Mitridate\,\orcidlink{0000-0003-2898-5844}}
\affiliation{Abdus Salam Center for Theoretical Physics, Imperial College, London, SW7 2AZ, United Kingdom}

\author{David Wright\,\orcidlink{0000-0003-1562-4679}}
\affiliation{Abdus Salam Center for Theoretical Physics, Imperial College, London, SW7 2AZ, United Kingdom}

\begin{abstract}
\noindent Astrometric surveys provide a probe of the nanohertz gravitational-wave spectrum that is complementary to pulsar timing arrays. In this work, we perform the first search for a stationary, isotropic and unpolarized gravitational-wave background (GWB) in the epoch astrometry of Gaia Data Release 4 (DR4). Previous astrometric searches relied on quasar proper motions, i.e. the linear motion of the sources fitted over the observing span $T$, which restricts their sensitivity to $f\lesssim1/T\simeq6$\,nHz. We analyze the time series of $1.2\times10^{8}$ along-scan position measurements of $1.67\times10^{6}$ quasars of the Gaia-CRF4, which extends the sensitivity to higher frequencies. 
After marginalizing over instrumental errors common to all quasars, we find no evidence for a GWB, and we place upper limits on its spectrum between $6$ and $150$\,nHz.
For a power-law spectrum with $\alpha_{\rm gwb}=-2/3$, we find $A_{\rm gwb}<8.2\times10^{-12}$ at $95\%$ credibility. Although not yet competitive with pulsar timing arrays, these are the first astrometric constraints on a GWB above $1/T$, and for $\alpha_{\rm gwb}\gtrsim-0.3$ they are tighter than those obtained from the Gaia-CRF4 quasar proper motions.
\end{abstract}

\maketitle

\section{Introduction}
\noindent Several pulsar timing array (PTA) collaborations have recently opened a window into the low-frequency gravitational-wave (GW) universe by detecting a gravitational-wave background (GWB) at nHz frequencies~\cite{NANOGrav:2023gor, EPTA:2023fyk, Reardon:2023gzh, Xu:2023wog, Miles:2024seg, InternationalPulsarTimingArray:2023mzf}. While a population of supermassive black hole binaries (SMBHBs) is the most plausible source~\cite{NANOGrav:2023hfp, EPTA:2023xxk}, the GWB's spectral properties alone cannot yet rule out possible cosmological sources~\cite{NANOGrav:2023hvm, EPTA:2023xxk}. One of the most promising ways to identify and characterize the source of the GWB is to search for the features imprinted on it by the discreteness of the \mbox{SMBHB} population, such as anisotropies~\cite{Gardiner:2023zzr, Lemke:2024cdu}, non-Gaussianities~\cite{Xue:2024qtx, Lamb:2025niq, Kuntz:2026usl}, and individually resolvable binaries~\cite{Sesana:2008xk, Rosado:2015epa, Kelley:2017vox, Becsy:2022pnr, Gardiner:2023zzr, Becsy:2023qul, Sato-Polito:2024lew, Gardiner:2025mwf}. These features are expected to be more pronounced at higher frequencies, where fewer binaries contribute to the signal and where astrometric observations can play an important role in complementing PTAs.

A GW signal appears in astrometric data as correlated, time-dependent deflections in the apparent source positions. To date, searches for this signal have focused on quasar proper motions, measured either with very long baseline interferometry~\cite{Gwinn:1996gv, Darling:2018hmc} or with Gaia~\cite{Darling:2018hmc, Jaraba:2023djs, Darling:2024myz, Contaldi:2026clh, Akhmetov:2026cmi}. A source's proper motion is the slope of a linear fit to its positions over the observing span, $T$, and is therefore mostly sensitive to GWs with periods longer than the observing span, $f\lesssim1/T$. In this respect, these searches are the astrometric counterpart to PTA searches for sub-nHz GWs, which use the secular drifts that such waves induce in the parameters of the pulsar timing model~\cite{DeRocco:2022irl, DeRocco:2023qae, Zheng:2025tcm}.

Following the Gaia Data Release 4 (DR4), the Gaia collaboration~\cite {gaiacollaboration2026gaiadatarelease4} and independent groups~\cite {Akhmetov:2026cmi} searched for a GWB using the proper motions of quasars in the Gaia celestial reference frame (Gaia-CRF4). However, for the first time, Gaia DR4 also contains epoch astrometry, i.e., the time series of the individual position measurements of each source. In this work, we perform the first search for a GWB in Gaia DR4 epoch astrometry. This allows us to extend the sensitivity of these observations to frequencies above $1/T\simeq6\,$nHz, where the GW-induced deflections  oscillate within the observing span and are largely averaged out in the fitted proper motions.

Analyzing epoch astrometry data, however, poses two challenges. The first is computational, since the quasar data alone consist of $\mathcal{O}(10^8)$ observations. To make the problem tractable, we use the formalism developed in Ref.~\cite{methods_paper}, which compresses the data by almost five orders of magnitude by projecting the epoch-astrometry residuals onto vector spherical harmonics on the sky and Fourier modes in time. From these compressed data, we build a likelihood fast enough for Markov chain Monte Carlo sampling and use it to perform the first Bayesian search for a GWB in epoch astrometry.

The second challenge is the control of systematic errors. The residuals contain errors from the Astrometric Global Iterative Solution (AGIS) fit to the data, e.g., errors in each source's astrometric parameters and in the satellite attitude and calibration parameters. Following Ref.~\cite{methods_paper}, we analytically marginalize over the source parameters, and leave the computationally expensive marginalization over the attitude, calibration, and global parameters to future work. After this marginalization, we still find noise that is correlated among quasars and strongest at one and two cycles per year, so we also marginalize over a set of templates for this common-mode error. We test the result against noise realizations from the data by randomizing the sign of each quasar's residuals, which lets us calibrate the noise level and expected upper limits without instrument simulations.

Finding no evidence for a GWB, we place upper limits on its characteristic strain, $h_c(f)$, between $6$ and $150$\,nHz, extending astrometric constraints beyond the $f\lesssim6$\,nHz band accessible to quasar proper motions.

This paper is organized as follows. In Sec.~\ref{sec:data}, we describe the Gaia DR4 data used in our analysis, the quality cuts, and the noise calibration. In Sec.~\ref{sec:data_model}, we introduce the model used to characterize the stochastic properties of the astrometric residuals, which we then use to construct the astrometric likelihood and the noise realizations presented in Sec.~\ref{sec:likelihood}. We validate the noise model and present the GWB search results in Sec.~\ref{sec:results}, and we conclude in Sec.~\ref{sec:conclusions}.

\section{Gaia DR4 epoch astrometry data}\label{sec:data}
\noindent Gaia DR4 is based on 66 months of observations, from 2014 July 25 to 2020 January 20, and contains time-resolved measurements of the positions of about $2.8\times10^{9}$ sources, projected along Gaia's scanning direction\footnote{Gaia measurements are much more precise along the scan direction than across it. While across-scan positions are also measured for brighter sources, for sources fainter than $G=13$, which include nearly all the quasars, only the along-scan position is measured.} and taken each time a source, seen through either of Gaia's two telescopes, crosses one of the nine astrometric-field CCDs~\citep{GaiaDR4content,Hernandez2026}.
Gaia scans the sky continuously, spinning with a period of six hours about an axis kept at $45^\circ$ from the direction of the Sun and precessing about it with a period of 63 days~\cite{GaiaMission2016}. The two telescopes point in directions separated by the basic angle of $106.5^\circ$, so that a source seen through one telescope is usually seen through the other about $106$ minutes later. 

The precision of these measurements ranges from about $0.1$\,mas for bright stars, where it is limited by calibration errors, to a few mas at $G\simeq20$.
These time-resolved observations are combined in the Astrometric Global Iterative Solution (AGIS)~\cite{Lindegren2012, Hernandez2026}, in two steps. The primary solution fits, simultaneously, the satellite attitude, the instrument calibration, a set of global parameters and the astrometric parameters (position, parallax, proper motion and pseudocolor) of about
$2.7\times10^{7}$ well-behaved primary sources. With the attitude, calibration and global parameters fixed at these values, the secondary solution then fits the astrometric parameters of every other source, one at a time.

\begin{figure}
\centering
\includegraphics[width=\columnwidth]{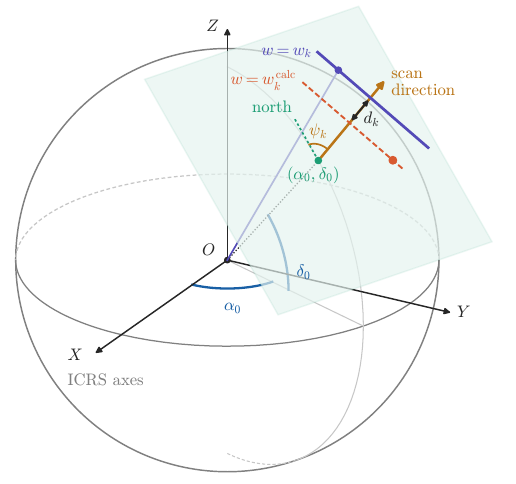}
\caption{Local plane coordinates of the Gaia DR4 epoch astrometry. Directions are drawn as unit vectors from $O$, with axes aligned with the ICRS. The plane is tangent to the unit sphere at the reference point $(\alpha_0,\delta_0)$, the catalog position of the source at J2017.5. 
The scan direction (orange arrow) forms an angle $\psi_k$ with the north direction, measured toward east, and $w$ is the source coordinate along it. The source direction as seen from Gaia (purple line) meets the plane at the purple dot, which lies on the line $w=w_k$, while the red dot is the position predicted by the single-star model at $\tau_k$, which lies on the line $w=w_k^{\rm calc}$. The residual $d_k=w_k-w_k^{\rm calc}$ is the separation of the two lines along the scan direction.}
\label{fig:lpc}
\end{figure}
\subsection{Residuals Construction}\label{subsec:res_construction}
\noindent Our search for a GWB signal takes place in the astrometric residuals, i.e.\ the differences between the measured along-scan positions and those predicted by the AGIS single-star model, given the published astrometric parameters of each source. Gaia DR4 does not release the residuals; we construct them from the published measurements and astrometric parameters as
\begin{equation}
    d_k = w_k - w_k^{\rm calc}(\vec{\beta}_{s_k}),
\end{equation}
where $w_k$ is the along-scan coordinate of the source $s_k$ observed in the $k^{\rm th}$ measurement, obtained after applying the attitude and calibration fitted by AGIS and correcting for aberration and gravitational light bending, and $w_k^{\rm calc}$ is the value predicted by the single-star model from the astrometric parameters of the source, $\vec{\beta}_{s}=(\alpha_s, \delta_s, \varpi_s, \mu_{\alpha^*,s}, \mu_{\delta,s}, \hat\nu_{{\rm eff},s})$: position, parallax, proper motion and pseudocolor. For a single star,
\begin{equation}\label{eq:single_star}
    w_k^{\rm calc} = \tau_k\,\mu_{w,k} + \varpi\,\Pi_{w,k} - C_{w,k}\,\Delta\nu_{\rm eff},
\end{equation}
where $\tau_k = t_k + \Delta t_k - t_{\rm ep}$ is the observation time referred to the solar-system barycenter, with $t_k$ the time of the measurement at Gaia, $\Delta t_k$ the light-travel time between Gaia and the barycenter along the direction of the source, and $t_{\rm ep} = {\rm J}2017.5$ the reference epoch of DR4; $\mu_{w,k} = \mu_{\alpha^*}\sin\psi_k + \mu_\delta\cos\psi_k$ is the proper motion along the scan direction, whose position angle $\psi_k$ is measured from north toward east; $\Pi_{w,k}$ is the along-scan parallax factor; and $C_{w,k}$ is the color factor, i.e.\ minus the derivative of $w_k$ with respect to the effective wavenumber, multiplying $\Delta\nu_{\rm eff} = \hat\nu_{\rm eff} - \nu_{\rm eff}^{\rm used}$, the difference between the fitted pseudocolor and the effective wavenumber $\nu_{\rm eff}^{\rm used}$ assumed by AGIS when calibrating the measurement.
Both $w_k$ and $w_k^{\rm calc}$ are defined in a plane tangent to the celestial sphere at a reference point $(\alpha_0,\delta_0)$, defined as the catalog position of the source at $t_{\rm ep}$ in the Barycentric Celestial Reference System (BCRS), with axes aligned with the International Celestial Reference System (ICRS) as realized by Gaia-CRF4, as shown in Fig.~\ref{fig:lpc}.

We source the time-resolved measurements from the \texttt{epoch\_astrometry} table of the Gaia DR4~\citep{Hernandez2026,GaiaDR4doc}, retrieved through the DataLink service of the \href{https://gea.esac.esa.int/archive/}{Gaia ESA Archive}. Each row of this table corresponds to one transit of a source and stores the per-CCD quantities as arrays over the sky-mapper and the nine astrometric-field CCDs, of which we use only the latter. The astrometric parameters $\vec{\beta}_s$ are instead taken from the \texttt{all\_source\_astrometry} table, which contains the AGIS single-star solutions to which the epoch astrometry is referred. Table~\ref{tab:parameters} summarizes the parameters we used to construct the residuals.

Each transit of a source provides up to nine such measurements, one for each astrometric-field CCD, which are taken within about forty seconds of each other. Since the deflection induced by a GWB at nHz frequencies is constant over a transit, we reduce each transit to a single residual by taking the inverse-variance-weighted mean of the residuals of the CCDs that were used by AGIS, which gives a formal error $\sigma_{{\rm tr},k}$ for the transit. In the following, the index $k$ labels transits, and $d_k$ denotes the residual for transit $k$.

\begin{table}
\renewcommand{\arraystretch}{1.2}
\centering
\footnotesize
\setlength{\tabcolsep}{4pt}
\begin{tabular}{lll}
\hlinewd{1pt}
\textbf{Symbol} & \textbf{DR4 column} & \textbf{Description} \\
\hlinewd{1pt}
\multicolumn{3}{c}{\textbf{Per source, from \texttt{all\_source\_astrometry}}} \\
$t_{\rm ep}$ & \texttt{ref\_epoch} & reference epoch (J2017.5) \\
$\varpi$ & \texttt{parallax} & parallax (mas) \\
$\mu_{\alpha^*},\,\mu_\delta$ & \texttt{pmra}, \texttt{pmdec} & proper motion (mas\,yr$^{-1}$) \\
$\hat\nu_{\rm eff}$ & \texttt{pseudocolour} & pseudocolor ($\mu$m$^{-1}$) \\
\hlinewd{0.5pt}
\multicolumn{3}{c}{\textbf{Per source, from} \texttt{epoch\_astrometry}} \\
$s$ & \texttt{source\_id} & source identifier \\
$(\alpha_0,\delta_0)$ & \texttt{ra0}, \texttt{dec0} & tangent point (deg) \\
$\nu_{\rm eff}^{\rm used}$ & \parbox[t]{2.2cm}{\raggedright\texttt{nu\_eff\_used\_in\_}\\\texttt{astrometry}\strut} & assumed color ($\mu$m$^{-1}$) \\
$\sigma_{{\rm exc},s}$ & \parbox[t]{2.2cm}{\raggedright\texttt{agis\_source\_}\\\texttt{excess\_noise}\strut} & source excess noise (mas) \\
\hlinewd{0.5pt}
\multicolumn{3}{c}{\textbf{Per transit, from} \texttt{epoch\_astrometry}}\\
-- & \texttt{transit\_id} & transit identifier \\
$\Delta t_k$ & \texttt{obs\_time\_bary\_corr} & barycentric correction (ns) \\
$\Pi_{w,k}$ & \texttt{parallax\_factor\_al} & along-scan parallax factor \\
\hlinewd{0.5pt}
\multicolumn{3}{c}{\textbf{Per CCD, from} \texttt{epoch\_astrometry}} \\
$t_k$ & \texttt{obs\_time\_tcb} & observation time (ns) \\
$\psi_k$ & \texttt{scan\_pos\_angle} & scan angle (deg) \\
$w_k$ & \texttt{centroid\_pos\_al} & along-scan coordinate (mas) \\
$\sigma_{w,k}$ & \parbox[t]{2.2cm}{\raggedright\texttt{centroid\_pos\_}\\\texttt{error\_al}\strut} & along-scan error (mas) \\
$C_{w,k}$ & \texttt{colour\_factor\_al} & color factor (mas\,$\mu$m) \\
-- & \texttt{used\_by\_agis\_al} & AGIS selection flag \\
\hlinewd{1pt}
\end{tabular}
\caption{Gaia DR4 quantities used to construct the residuals and their noise, grouped by the table that contains them. \texttt{all\_source\_astrometry} is queried through the Table Access Protocol (TAP) service of the Gaia ESA Archive; \texttt{epoch\_astrometry} is retrieved through DataLink (retrieval type \texttt{EPOCH\_ASTROMETRY}). Per-transit quantities are evaluated at the crossing of the fourth astrometric-field CCD (AF4) and apply to all CCDs of the transit. Observation times are given in nanoseconds of Barycentric Coordinate Time (TCB) since J2010.0; the pseudocolor is given only for six-parameter solutions. The along-scan error $\sigma_{w,k}$ combines in quadrature the formal centroiding error and the calibration excess noise.}
\label{tab:parameters}
\end{table}

\subsection{Sample selection and quality cuts}\label{subsec:selection}
\noindent \noindent We restrict our analysis to quasar epoch astrometry. This has two advantages. First, quasars have negligible parallaxes and intrinsic proper motions, so their motion is well described by the single-star model in Eq.~\eqref{eq:single_star}. Second, their distances are much larger than the wavelengths of the GWs we consider, so the deflection depends only on the GW field at the observer, not on that at the source~\cite{Book:2010pf, Mihaylov:2018uqm, OBeirne:2018slh, Qin:2018yhy, Golat:2022hjf, Mentasti:2025ttn}. We use sources from the Gaia-CRF4 with a mean magnitude $G\le20.5$, the same selection adopted for the proper-motion analysis in Ref.~\cite{gaiacollaboration2026gaiadatarelease4}. This selection contains $1\,677\,255$ quasars, for which the DR4 epoch astrometry provides $1.37\times10^{8}$ transits.

We also apply three quality cuts designed to remove the non-Gaussian tails of the residuals without reference to any signal. We first require at least three CCD measurements per transit, and we reject transits whose measurements are mutually inconsistent, i.e., whose scatter about the transit mean has a $\chi^2$ $p$-value below $10^{-4}$. We then fit the five astrometric parameters of each source to its residuals and remove transits that deviate from this fit by more than five standard deviations. Finally, we keep sources with at least ten transits and a unit weight error below $1.4$. Table~\ref{tab:cuts} lists the numbers removed at each step; the final sample contains $1\,666\,449$ quasars and $1.19\times10^{8}$ transits over a time span of $T=5.28$\,yr, with a median of $67$ transits per quasar.

\begin{table}
\renewcommand{\arraystretch}{1.2}
\centering
\footnotesize
\begin{tabular*}{\columnwidth}{@{\extracolsep{\fill}}lr@{}}
\hlinewd{1pt}
\textbf{Step} & \textbf{Number} \\
\hlinewd{0.5pt}
Transits in the input & 137\,002\,930 \\
\quad fewer than three CCD measurements & 15\,646\,171 \\
\quad inconsistent CCD measurements & 2\,425\,529 \\
\quad more than $5\sigma$ from the source fit & 59\,853 \\
Sources in the input & 1\,677\,255 \\
\quad fewer than ten transits & 6\,721 \\
\quad unit weight error above 1.4 & 4\,085 \\
\hlinewd{0.5pt}
Sources kept & 1\,666\,449 \\
Transits kept & 118\,616\,467 \\
\hlinewd{1pt}
\end{tabular*}
\caption{Quality cuts applied to the epoch astrometry of the Gaia-CRF4 quasars with $G\le20.5$. Indented rows give the number of transits or sources removed at each step.}
\label{tab:cuts}
\end{table}

\subsection{Noise calibration}\label{subsec:noise_analyses}
\noindent The formal errors of the transits, $\sigma_{{\rm tr},k}$, account only for the uncertainty of the individual CCD measurements, and they underestimate the scatter of the residuals. AGIS describes the additional scatter of each source $s$ with excess noise, $\sigma_{{\rm exc},s}$. However, this excess noise is estimated using all transits, including those we remove with the cuts described above. We therefore recalibrate the noise on our own sample, and we model the variance of each transit as
\begin{equation}
    \sigma_k^2=\big(\lambda\,\sigma_{{\rm tr},k}\big)^2+\big(\kappa\,\sigma_{{\rm exc},s_k}\big)^2\,,
    \label{eq:noise_cal}
\end{equation}
where $\sigma_{{\rm exc},s}$ is given by \texttt{agis\_source\_excess\_noise} in the \texttt{epoch\_astrometry} table, and $\lambda$ and $\kappa$ are two constants. This expression rescales the formal errors and adds a fraction of the excess noise. We calibrate the two constants on a random $3\%$ of the sample ($50\,251$ quasars), by requiring that the total $\chi^2$ of the five-parameter fits equals the total number of degrees of freedom. We first determine $\lambda$ from the sources without excess noise, and we then determine $\kappa$ from the remaining sources, keeping $\lambda$ fixed.

A single rescaling across all quasars would misjudge the noise of the brightest quasars in the catalog, which carry the most information per source. Therefore, we calibrate $\lambda$ and $\kappa$ in eight bins of magnitude, with edges at $G=17$, $18$, $18.5$, $19$, $19.5$, $20$ and $20.5$. We find that $\lambda$ lies between $1.03$ and $1.04$ in every bin, while $\kappa$ decreases from $0.63$ for $17<G<18$ to $0.49$ for $20<G<20.5$. With this calibration and after the cuts, the normalized residuals have a variance of $1.000$ and an excess kurtosis of $0.34$, compared with $1.34$ before the cuts.

\section{Data model}\label{sec:data_model}
\noindent We model the along-scan residuals as the sum of a deterministic component, arising from errors in the AGIS model parameters treated at linear order, and two stochastic components: one associated with a potential GWB signal, and one describing the measurement noise. Specifically, we write the along-scan residuals for the $k^{\rm th}$ transit as:
\begin{equation}\label{eq:data_model}
    d_k = \hat{\vec{e}}_k\cdot \delta\vec n(\hat{\vec{n}}_{s_k},t_k)+(\mat{M} \vec{\epsilon})_k + \xi_k\,.
\end{equation}
In the remainder of this section, we will define and discuss each of these three terms.

\subsection{GWB Component}\label{subsec:gwg_component}
\noindent The first term on the right-hand side of Eq.~\eqref{eq:data_model} describes the GWB contribution to the residuals, projected in the along-scan direction for the $k^{\rm th}$ transit, $\hat{\vec e}_k$. The astrometric deflection produced by the GWB is a transverse vector field on the sphere, which can be decomposed into vector spherical harmonics with time-dependent coefficients,
\begin{equation}\label{eq:dn_expansion}
    \delta\vec n(\hat{\vec n},t)=\sum_{X\in\{E,B\}}\sum_{\ell=2}^{\infty}\sum_{m=-\ell}^{\ell}
    a^X_{\ell m}(t)\,\vec Y^X_{\ell m}(\hat{\vec n})\,,
\end{equation}
where $\vec Y^E_{\ell m}$ and $\vec Y^B_{\ell m}$ are the gradient (or spheroidal) and curl (or toroidal) vector
spherical harmonics,
\begin{equation}
\vec Y^E_{\ell m}=\frac{\nabla Y_{\ell m}}{\sqrt{\ell(\ell+1)}},\qquad
\vec Y^B_{\ell m}=\hat{\vec n}\times\vec Y^E_{\ell m},
\end{equation}
built from the real, orthonormal, scalar spherical harmonics $Y_{\ell m}$,\footnote{$Y_{\ell m}=\sqrt2\,(-1)^m\,{\rm Re}\,Y_\ell^m$
for $m>0$, $Y_{\ell0}=Y_\ell^0$ and $Y_{\ell m}=\sqrt2\,(-1)^m\,{\rm Im}\,Y_\ell^{|m|}$ for $m<0$, with $Y_\ell^m$ the
complex harmonics with the Condon--Shortley phase.} and satisfying
$\int\vec Y^X_{\ell m}\cdot\vec Y^{X'}_{\ell'm'}\,{\rm d}\Omega=\delta^{XX'}\delta_{\ell\ell'}\delta_{mm'}$.
The expansion starts at $\ell=2$ because vector harmonics do not exist for $\ell=0$, and in general relativity a GWB produces no dipole deflection \cite{Contaldi:2026clh}.

For a Gaussian, isotropic, stationary and unpolarized GWB, the coefficients of this expansion are zero-mean Gaussian processes with a two-point function given by:
\begin{equation}\label{eq:two_point}
    \langle a^X_{\ell m}(t)\,a^{X'}_{\ell' m'}(t')\rangle =\delta_{XX'}\delta_{\ell\ell'}\delta_{mm'}\, C_\ell^X C(t-t')\,.
\end{equation}
For sources at distances much larger than a GW wavelength, the deflection pattern produced by a GW does not depend on its frequency, which is why Eq.~\eqref{eq:two_point} factorizes into an angular and a temporal part. In this limit, the angular power spectrum, $C_\ell^X$, reduces to~\cite{Book:2010pf, Mihaylov:2018uqm, OBeirne:2018slh, Qin:2018yhy, Golat:2022hjf, Mentasti:2025ttn}
\begin{equation}
    \ell(\ell+1)\,C^X_\ell \propto \frac{(\ell-2)!}{(\ell+2)!}, \qquad \ell\ge2,
\end{equation}
with $C_\ell^E=C_\ell^B$ and where the normalization constant is fixed by requiring that $\sum_\ell (2\ell+1)(C^E_\ell + C^B_\ell)/4\pi = 1$; the spectrum falls as $\ell^{-6}$ and is dominated by the quadrupole. 
In turn, the time correlations are connected to the residuals power spectral density (PSD), $S(f)$, by the Wiener-Khinchin theorem:
\begin{equation}\label{eq:C}
    C(t-t')=\int_0^\infty df\,S(f) \cos[2\pi f(t-t')]\,,
\end{equation}
where the residuals PSD is related to $\Omega_{\rm GW}$, the energy density of the GWB per logarithmic frequency interval as a fraction of the closure density, and to the characteristic strain, $h_c$, by
\begin{equation}
    S(f) = \frac{H_0^2}{4\pi^2 f^3}\,\Omega_{\rm GW}(f) = \frac{h_c^2(f)}{6f}\,.
    \label{eq:psd}
\end{equation}
In this work, we consider two parameterizations of the characteristic strain:
\begin{itemize}
\item a \emph{power law}, with amplitude $A_{\rm gwb}$ and slope $\alpha_{\rm gwb}$,
\begin{equation}
h_c(f)=A_{\rm gwb}\left(\frac{f}{1\,{\rm yr}^{-1}}\right)^{\alpha_{\rm gwb}};
\label{eq:powerlaw}
\end{equation}
\item a \emph{free spectrum}, in which $h_c(f)$ is constant within each of $N_b=12$ frequency bands and is described by the $N_b$ independent values $h_{c,b}$. The first band covers $f<0.5\,{\rm yr}^{-1}\simeq16\,$nHz, where the signal is largely degenerate with the astrometric component of the AGIS model, while the next ten bands are logarithmically spaced between $0.5\,{\rm yr}^{-1}$ and $4.73\,{\rm yr}^{-1}\simeq150\,$nHz, so that the upper edge of each band is $1.25$ times its lower edge. The last band contains all frequencies above $150\,$nHz, which are present in the compressed data only through aliasing of the scanning law. We include it so that power at these frequencies is not attributed to the lower bands, but we do not report a constraint on its value.
\end{itemize}
In both cases, we collect the parameters of the signal model in the vector $\vec\theta$, i.e., $\vec\theta=(A_{\rm gwb},\alpha_{\rm gwb})$ for the power law or $\vec\theta=\{h_{c,b}\}_{b=1}^{N_b}$ for the free spectrum.

\subsection{AGIS Component}\label{subsec:agis_component}
\noindent The second term on the right-hand side of Eq.~\eqref{eq:data_model} describes, at linear order, how errors in the AGIS parameters propagate to the residuals. We denote by $\vec{\epsilon}=\hat{\vec{x}}-\vec{x}_{\rm true}$ the errors of the $n_\epsilon$ parameters, where $\hat{\vec{x}}$ and $\vec{x}_{\rm true}$ are their best-fit and true values. The design matrix $\mat{M}$ has one row for each of the $N_{\rm obs}$ transits and one column for each parameter, and its entries are the derivatives of the residuals with respect to the parameters, evaluated at the best-fit values:
\begin{equation}
    M_{kp} \equiv \left.\frac{\partial d_k(\vec{x})}{\partial x_p}\right|_{\vec{x}=\hat{\vec{x}}}\,,
\end{equation}
where $d_k(\vec{x})$ is the residual of the $k$-th transit with respect to the AGIS model evaluated at the parameter values $\vec{x}$.

A complete design matrix would contain the derivatives with respect to the source, attitude, calibration, and global parameters of AGIS~\cite{methods_paper}. However, although the pipeline of Ref.~\cite{methods_paper} can marginalize over all of them, in this work we explicitly include only the source parameters, and we leave the computationally expensive marginalization over the attitude, calibration, and global parameters to future work. Instead, we describe the errors in the attitude, calibration, and global parameters with two phenomenological blocks, so that $\mat M$ consists of three blocks in total. We adopt flat priors on the parameters of all blocks, which we treat as the limit $(\Sigma_\epsilon)_{pp}\to\infty$ of a zero-mean Gaussian prior, $\vec{\epsilon}\sim\mathcal{N}(\vec{0},\mat{\Sigma}_\epsilon)$, with diagonal covariance $\mat{\Sigma}_\epsilon$.
 
The source block contains six parameters for each quasar: the five astrometric parameters of the single-star model of Sec.~\ref{sec:data}, and an offset $\Delta\nu_{\rm eff}$ of its effective wavenumber. The latter column is the color factor $C_{w,k}$, averaged over the CCDs of each transit in the same way as the residuals, and it absorbs the shift in image centroids caused by an error in the assumed source color.

The first phenomenological block approximates the attitude, calibration, and global components and describes the along-scan errors shared by all sources observed with the same instrumental configuration. For each time bin $i$ of ten days and each of the two fields of view $v$, we include the template
\begin{equation}
    \delta w_{iv}(\Omega_{\rm spin})\!=\!a_{iv}+\sum_{m=1}^{4}\!\big[c^m_{iv}\cos (m\,\Omega_{\rm spin})+s^m_{iv}\sin (m\,\Omega_{\rm spin})\big],
    \label{eq:template}
\end{equation}
where $m$ labels the harmonics and $\Omega_{\rm spin}$ is the spin phase of the transit. As Gaia spins, each telescope sweeps out a circle on the sky, and $\Omega_{\rm spin}$ gives the position of the source along this circle, as an angle measured from the point closest to the Sun. The offsets $a_{iv}$ describe a slow variation in the along-scan zero point of each field, including a variation in the basic angle between the two fields. In contrast, the harmonics describe an error that repeats with the six-hour spin period, the known signature of thermal variation in the basic angle. The $192$ time bins yield $3402$ constrained amplitudes, shared by all the quasars.

The second phenomenological block contains the $360$ deflection patterns with $2\le\ell\le6$ that oscillate at one and two cycles per year, the frequencies most affected by scanning systematics. As a result, we do not attribute the residual components along these patterns to the GWB. The errors that the three blocks do not capture raise the noise level of the compressed data, which we account for in Sec.~\ref{subsec:noise_component}.

\subsection{Noise Component}\label{subsec:noise_component}
\noindent The third and last term on the right-hand side of Eq.~\eqref{eq:data_model} describes the measurement noise of the individual transits. We assume this noise to be white, such that
\begin{equation}
    \langle \xi_k\,\xi_{k'}\rangle = s^2\,\delta_{kk'}\,\sigma_k^2\equiv s^2 N_{kk'}\,,
    \label{eq:noise}
\end{equation}
where $\sigma_k$ is the calibrated error of Eq.~\eqref{eq:noise_cal}, which defines the diagonal noise covariance $\mat{N}$, and $s^2$ is a single factor common to all the transits. This factor is the analog of the parameter EFAC that multiplies the white-noise errors of each pulsar in PTA analyses, with ${\rm EFAC}\equiv s$, although here a single factor applies to the whole data set. 
We introduce it because the marginalization over the parameters of the AGIS model discussed in Sec.~\ref{subsec:agis_component} does not completely remove the common-mode error. As shown in Sec.~\ref{subsec:validation}, the residual error raises the noise level of the compressed data by the same amount, within uncertainties, in all the multipoles and harmonics that we retain, so that a single factor is enough to describe it.
We sample $s^2$ together with the GWB parameters, with the prior given in Table~\ref{tab:priors}, and marginalize over it when reporting upper limits on the GWB spectrum.

\begin{table*}
\centering
\renewcommand{\arraystretch}{1.2}
\setlength{\tabcolsep}{7pt}
\begin{tabular}{llll}
\hlinewd{1pt}
\textbf{Parameter} & \textbf{Description} & \multicolumn{2}{c}{\textbf{Prior}} \\
\cmidrule(l){3-4}
& & \textbf{Posteriors} & \textbf{Upper limits} \\
\hlinewd{1pt}
\multicolumn{4}{c}{\textit{Power-law spectrum, HD correlations}} \\
$A_{\rm gwb}$ & strain amplitude at $1\,\mathrm{yr}^{-1}$
& log-uniform $[10^{-15}, 10^{-8}]$ & uniform $[0, 10^{-8}]$ \\
$\alpha_{\rm gwb}$ & spectral index
& uniform $[-1.5, 3]$ & fixed, values in $[-1, 1.5]$ \\
\midrule
\multicolumn{4}{c}{\textit{Free spectrum, HD correlations}} \\
$h_{c,b}$ & strain in each of the $N_b=12$ bands
& log-uniform $[10^{-15}, h_{\max}]$ & uniform $[0, h_{\max}]$ \\
\midrule
\multicolumn{4}{c}{\textit{Noise}} \\
$s^2$ & noise variance rescaling (${\rm EFAC}^2$)
& log-uniform $[0.5, 3]$ & log-uniform $[0.5, 3]$ \\
\bottomrule
\end{tabular}
\caption{Priors used in this analysis. Posterior distributions are derived with log-uniform priors on the
amplitude parameters, and upper limits with uniform priors. The upper edge $h_{\max}$ of the strain prior is set in each band to 30 times the expected $95\%$ upper limit of that band, and lies between $5\times10^{-10}$ and $1.8\times10^{-9}$, which is far above the values allowed by the data. The power-law and free-spectrum models are fitted in two separate analyses, and the noise factor $s^2$ is a free parameter with the same prior in both of them.}
\label{tab:priors}
\end{table*}

\section{The astrometry likelihood}\label{sec:likelihood}
\noindent In this section, we review the procedure developed in Ref.~\cite{methods_paper}, which we follow to construct the likelihood used in our analysis. We refer the reader to that work for further details, in particular on the more technical aspects of the AGIS marginalization, and for a validation of the pipeline.

Given the data model of Sec.~\ref{sec:data_model}, and after marginalizing over the linearized errors of the AGIS parameters, the likelihood of the epoch-astrometry residuals reads, up to a constant,
\begin{equation}\label{eq:full_likelihood}
    p(\vec d|\vec\theta,s^2)=\frac{\exp\big[-\frac12\vec d^T(\mat C+\mat M\mat\Sigma_\epsilon\mat M^T)^{-1}\vec d\big]}{\sqrt{\det\big[2\pi(\mat C+\mat M\mat\Sigma_\epsilon\mat M^T)\big]}}\,,
\end{equation}
where $\vec d$ is the vector of the $N_{\rm obs}$ residuals, and $\mat C=s^2\mat N+\mat C_{\rm gw}$ is the $N_{\rm obs}\times N_{\rm obs}$ matrix containing the correlations of the residuals. Here $\mat N$ is the noise covariance of Eq.~\eqref{eq:noise}, and $\mat C_{\rm gw}$ contains the two-point function of Eq.~\eqref{eq:two_point}, evaluated at the times and positions of the transits and projected along the scan directions,
\begin{equation}\label{eq:Cgw}
\begin{split}
(\mat C_{\rm gw})_{kk'}&=\sum_{X\ell m}C^X_\ell\,C(t_k-t_{k'})\\
&\quad\times\big[\hat{\vec e}_k\cdot\vec Y^X_{\ell m}(\hat{\vec n}_{s_k})\big]\big[\hat{\vec e}_{k'}\cdot\vec Y^X_{\ell m}(\hat{\vec n}_{s_{k'}})\big]\,.
\end{split}
\end{equation}

In principle, Bayesian inference for the GWB parameters could be performed with this exact likelihood. In practice, evaluating it is computationally infeasible, since $\mat C$ is a dense matrix with one row and one column for each of the $N_{\rm obs}\simeq1.2\times10^8$ residuals. The data are, however, a highly redundant measurement of the signal: the filtering by the observations and the steep angular power spectrum leave only a small number of modes of the deflection field that the data constrain. 
The central step of the method we developed in Ref.~\cite{methods_paper}, and that we now apply to Gaia DR4, exploits this redundancy by compressing the residuals into their noise-weighted projection onto a small set of basis functions, which we refer to as the \emph{compression basis}. This is the counterpart of the low-rank representations of the signal that are commonly used in PTA analyses  (see, for example, Refs.~\cite{Lentati2013,vanHaasteren2014,vanHaasteren2015,Johnson2024,Crisostomi2025,Deng2026}), and allows us to compress the data by almost five orders of magnitude. 

\subsection{Data compression}\label{subsec:compression}
\noindent We compress the residuals by projecting them onto $P\ll N_{\rm obs}$ basis functions. We collect these in the $N_{\rm obs}\times P$ matrix $\mat A$, whose columns contain the basis functions evaluated at each transit's time and source position and projected along its scan direction.
Our basis combines, for the angular dependence, the vector spherical harmonic expansion of Eq.~\eqref{eq:dn_expansion} truncated to $2\le\ell\le\ell_{\max}=6$ and, for the time dependence, a truncated Fourier series,
\begin{equation}\label{eq:fourier_basis}
    \phi_{2q-1}(t)=\cos(2\pi f_qt)\,,\qquad\phi_{2q}(t)=\sin(2\pi f_qt)\,,
\end{equation}
with $f_q=q/T_{\rm b}$ and $q=1,\ldots,N_f=10$. We set $T_{\rm b}=5$\,yr, slightly shorter than the observing span $T$, so that the harmonics $q=5$ and $10$ lie exactly at one and two cycles per year.\footnote{The choice of $T_{\rm b}$ and $N_f$ determines how much of the signal is retained, but it does not bias the results, since the covariance in the compressed basis, given by Eq.~\eqref{eq:Sigma_gw}, is computed for a GWB with power at all frequencies and not only at $f_q$. We estimate that only a few percent of the signal power below two cycles per year is lost in the worst case, with $\alpha_{\rm gwb}=1.5$.} The Fourier basis follows standard practice in PTA data analysis~\cite{Lentati2013,Johnson2024}, but other choices are possible, such as Legendre polynomials~\cite{Allen:2025waa} or local bases like splines and linear interpolation~\cite{Crisostomi2025,Deng2026}. This gives $P=1800$ basis functions, i.e., a cosine and a sine at each of the 10 frequencies for each of the 90 vector spherical harmonics, and the entries of $\mat A$ are
\begin{equation}\label{eq:A}
A_{k,(X\ell mj)}=\hat{\vec e}_k\cdot\vec Y^X_{\ell m}\big(\hat{\vec n}_{s_k}\big)\,\phi_j(t_k)\,.
\end{equation}

The compressed data, $\vec{z}$, and their Fisher matrix, $\mat{F}$, are then defined as
\begin{equation}\label{eq:z}
\vec z\equiv\mat A^T\midbar{\mat N}^{-1}\vec d\,,\qquad\mat F\equiv\mat A^T\midbar{\mat N}^{-1}\mat A\,,
\end{equation}
in which $\midbar{\mat N}\equiv\mat N+\mat M\mat\Sigma_\epsilon\mat M^T$ is the noise covariance after the marginalization over the AGIS parameters, and its inverse follows from the Woodbury identity as
\begin{equation}\label{eq:Nbar}
\midbar{\mat N}^{-1}=\mat N^{-1}-\mat N^{-1}\mat M\big(\mat M^T\mat N^{-1}\mat M\big)^{-1}\mat M^T\mat N^{-1}\,.
\end{equation}
This matrix satisfies $\midbar{\mat N}^{-1}\mat M=0$, so that the AGIS term of Eq.~\eqref{eq:data_model} does not contribute to $\vec z$. In addition, of the $P=1800$ functions in the compression basis, the $360$ with $q=5$ and $10$ are also columns of $\mat M$, and the corresponding entries of $\vec z$ and rows and columns of $\mat F$ therefore vanish. We drop these functions from the basis, which leaves $P_{\rm eff}=1440$ coefficients, for which $\mat F$ is positive definite.

Because $\vec z$ is linear in the residuals, which we assume to be Gaussian, it follows a zero-mean normal distribution. It is the sum of a GWB term and a noise term, $\mat A^T\midbar{\mat N}^{-1}\vec\xi$, whose covariances follow from Eqs.~\eqref{eq:z} and \eqref{eq:data_model}. Using $\midbar{\mat N}^{-1}\mat N\midbar{\mat N}^{-1}=\midbar{\mat N}^{-1}$, we find that the covariance of the noise term is $s^2\mat F$, while that of the GWB term is
\begin{equation}\label{eq:Sigma_gw}
    \mat\Sigma_{\rm gw}\equiv\mat A^T\midbar{\mat N}^{-1}\mat C_{\rm gw}\midbar{\mat N}^{-1}\mat A\,,
\end{equation}
so that the distribution for $\vec z$ is given by
\begin{equation}\label{eq:like_final}
\begin{split}
-2\ln p(\vec z|\vec\theta,s^2)={}&\vec z^T\big(s^2\mat F+\mat\Sigma_{\rm gw}\big)^{-1}\vec z\\
&+\ln\det\big(s^2\mat F+\mat\Sigma_{\rm gw}\big)\,.
\end{split}
\end{equation}
This likelihood accounts for the coupling between frequencies and $(\ell,m)$ modes induced by finite observing time and uneven sky coverage, and for the power outside the compression basis that irregular sampling projects onto it. This is in contrast to the diagonal covariance of the Fourier coefficients commonly adopted in PTA analyses~\cite{Lentati2013,Johnson2024}, which neglects these couplings. In fact, for a fixed noise level, Eq.~\eqref{eq:like_final} is equivalent to replacing $\mat C_{\rm gw}$ in Eq.~\eqref{eq:full_likelihood} with the low-rank form $\mat A\mat\Psi\mat A^T$ and choosing $\mat\Psi$ such that $\mat F\mat\Psi\mat F=\mat\Sigma_{\rm gw}$. As shown in Ref.~\cite{Deng2026} in the PTA context, this choice minimizes the Kullback--Leibler divergence between the full and low-rank likelihoods.

\begin{figure*}[th!]
\centering
\includegraphics{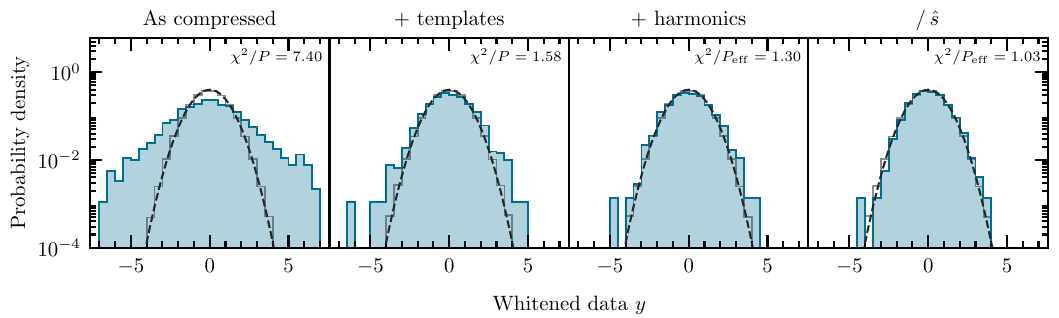}
\caption{Distribution of the whitened compressed residuals $\boldsymbol{y} = \boldsymbol{L}^{-1}\boldsymbol{z}$ of Eq.~\eqref{eq:whitened} at successive stages of the analysis, for the data (blue) and for the $200$ sign-flip realizations of Sec.~\ref{subsec:validation} (gray). From left to right: after marginalizing over the astrometric parameters of the sources only; after also marginalizing over the common-mode templates of Eq.~\eqref{eq:template}; after also marginalizing over the harmonics at one and two cycles per year; and after dividing the data by $\hat s$, where $\hat s^2=1.27$ is the ratio of the variances of the data and of the realizations. The dashed line shows the standard normal distribution expected if the noise model is correct and there is no GWB. Each panel shows $\chi^2/P$ for the data, where $\chi^2 = \boldsymbol{y}^T\boldsymbol{y}$, with $P=1800$ in the first two panels, and $\chi^2/P_{\rm eff}$ with $P_{\rm eff}=1440$ in the last two.} 
\label{fig:whitened_z}
\end{figure*}

To evaluate Eq.~\eqref{eq:Sigma_gw}, we truncate the sum in Eq.~\eqref{eq:Cgw} at $\ell\le\ell_{\rm sig}=12$, which leaves out a fraction $4\times10^{-4}$ of the power of the deflection field for HD correlations, and we replace the frequency integral in Eq.~\eqref{eq:C} with a sum over $N_{\tilde f}=314$ frequency bins of width $\Delta\tilde f_i$, centered on frequencies $\tilde f_i$ between $0.01/T$ and $2000/T$. Writing $\cos[2\pi f(t_k-t_{k'})]=\cos(2\pi ft_k)\cos(2\pi ft_{k'})+\sin(2\pi ft_k)\sin(2\pi ft_{k'})$, this gives $\mat C_{\rm gw}\simeq\mat A_{\rm sig}\mat B(\vec\theta)\mat A_{\rm sig}^T$, and therefore
\begin{equation}\label{eq:KBK}
    \mat\Sigma_{\rm gw}\simeq\mat K\mat B(\vec\theta)\mat K^T,\qquad\mat K\equiv\mat A^T\midbar{\mat N}^{-1}\mat A_{\rm sig}\,,
\end{equation}
where the $N_{\rm obs}\times P_{\rm sig}$ matrix $\mat A_{\rm sig}$ has the same form as $\mat A$ in Eq.~\eqref{eq:A}, but includes the multipoles up to $\ell_{\rm sig}$ and the functions $\phi_j(t)$ of Eq.~\eqref{eq:fourier_basis} evaluated at the $N_{\tilde f}$ frequencies $\tilde f_i$ instead of $f_q$. This gives $P_{\rm sig}=4N_{\tilde f}[(\ell_{\rm sig}+1)^2-4]\simeq2\times10^5$ columns.
The matrix $\mat B(\vec\theta)$ is diagonal and contains all the dependence on the parameters of the GWB, with diagonal entries
\begin{equation}\label{eq:B}
    B^X_{\ell mj}\equiv C^X_\ell\int_{\Delta\tilde f_{i(j)}}\!df\,S(f)\,,
\end{equation}
where $i(j)$ is the frequency bin of the $j^{\rm th}$ function, and we have assumed that the cosine and sine pairs in $\mat A_{\rm sig}$ are constant across each bin and equal to their values at its center.
The bins are logarithmically spaced between $0.01/T$ and $1/T$, with 20 bins per decade, and they have a width of $1/(10T)$ up to $3/T$ and of $1/(4T)$ up to $50/T\simeq300$~nHz. Over this range, which contains the frequencies of the compression basis and all the bands of the free spectrum we report, the bins are narrower than the $1/T$ scale over which the response of the compressed data varies. Above $50/T$, where the background reaches the compressed data only through aliasing of the scanning law, we use 66 logarithmically spaced bins up to $2000/T$, corresponding to a period of about one day.

Since $\midbar{\mat N}$ and $\mat M$ are fixed during the sampling, $\vec z$, $\mat F$, and $\mat K$ can be precomputed and then cached, so that each evaluation of the likelihood involves only these $P$-dimensional quantities and never returns to the $N_{\rm obs}\simeq1.2\times10^8$ residuals. 
This compression is analogous to map-making in CMB observations~\cite{Bond:1998zw, Borrill:1999kt}. In this language, $\vec z$ is the dirty map in harmonic space, i.e., the analog of the pseudo-$a_{\ell m}$ of a cut sky, while $\mat F^{-1}\vec z$ would be the maximum-likelihood map, with noise covariance $s^2\mat F^{-1}$. Equation~\eqref{eq:Sigma_gw} then plays the role of the relation between the pseudo-power spectrum and the full-sky power spectrum~\cite{Hivon:2001jp}: it expresses the covariance of $\vec z$ in terms of the spectra of the GWB, $C^X_\ell$ and $S(f)$, through a coupling that accounts for the sky coverage, the sampling and the marginalization over the AGIS parameters.

\section{Results}\label{sec:results}
\noindent In this section we present the results of our analyses. We start by checking that the compressed data obtained with the procedure of Sec.~\ref{sec:likelihood} are consistent with the noise model of Sec.~\ref{sec:data_model}. We then describe the searches for a GWB that we performed using these data.

\subsection{Validation of the noise model}\label{subsec:validation}
\noindent It follows from Eq.~\eqref{eq:like_final} that, in the absence of a GWB, the compressed data are Gaussian with covariance $s^2\mat F$. We test this prediction using the whitened compressed data
\begin{equation}\label{eq:whitened}
    \vec y \equiv \mat L^{-1}\vec z\,,
\end{equation}
where $\mat F=\mat L\mat L^T$ is the Cholesky decomposition of the Fisher matrix. For $s^2=1$, the components of $\vec y$ are independent standard normal variables, and $\chi^2\equiv\vec y^T\vec y$ follows a $\chi^2$ distribution with $P_{\rm eff}$ degrees of freedom.
Besides a GWB, a departure from this distribution would indicate noise or systematic errors not captured by our noise model, such as non-Gaussian noise or noise that is correlated in time or between sources.

To isolate the contribution of spatially correlated noise (or signals), we use \emph{sign-flip realizations}, which are obtained by multiplying the residuals of each source $s$ by a random sign $\varepsilon^r_s=\pm1$. Since the compressed data are linear in the residuals, $\vec z=\sum_s\vec z_s$, where $\vec z_s$ is the contribution of source $s$. We can then write the $r^{\rm th}$ realization of the sign-flip data as
\begin{equation}\label{eq:signflip}
    \vec z^{\,r}=\sum_s\varepsilon^r_s\,\vec z_s\,.
\end{equation}
This operation preserves the noise of each source, including any non-Gaussianity and time correlation, while it averages out the correlations between different sources. As a result, a GWB or a systematic error shared between sources, which adds coherently in $\vec z$, contributes to $\vec z^{\,r}$ only as additional, uncorrelated noise. In the following, we use 200 sign-flip realizations to calibrate the noise level of the compressed data and the significance of any excess, and to derive the expected upper limits in the absence of a GWB.

In Fig.~\ref{fig:whitened_z}, we show the distribution of $\vec{y}$ for both the data and the sign-flip realizations as we progressively marginalize over the components of the AGIS model discussed in Sec.~\ref{subsec:agis_component}.
We start with the data marginalized over the source parameters only. In this case, the sign-flip realizations give $\chi^2/P=1.03\pm0.03$, showing that our noise model describes the noise of the individual quasars at the 3\% level. In contrast, the data give $\chi^2/P=7.40$, with an excess kurtosis of 31 in the components of $\vec y$. Since sign flips preserve everything except the correlations between sources, this excess must arise from noise or systematic errors that are correlated among quasars.

The structure of the excess suggests an instrumental error, since it is largest in the harmonics at one and two cycles per year. For these, the $\chi^2$ values are 150 and 109 standard deviations above the mean of the sign-flip realizations, compared with 15 to 44 for the other harmonics (Table~\ref{tab:harmonics}). This is what we expect from errors that depend on the satellite's orientation relative to the Sun, such as those caused by solar heating. These errors follow the Sun across the sky and therefore repeat every year, so the excess appears at integer numbers of cycles per year.

\begin{table}[t]
\renewcommand{\arraystretch}{1.2}
\begin{tabular*}{\columnwidth}{@{\extracolsep{\fill}}lrrrrrrrrrr@{}}
\hlinewd{1pt}
$q$ & 1 & 2 & 3 & 4 & 5 & 6 & 7 & 8 & 9 & 10\\
\hlinewd{1pt}
Sources & 28 & 19 & 30 & 44 & 150 & 22 & 15 & 17 & 35 & 109\\
+ templates & 6.1 & 4.9 & 2.5 & 3.6 & 12 & 2.8 & 0.9 & 2.3 & 5.2 & 9.4\\
\hlinewd{1pt}
\end{tabular*}
\caption{Excess of the $\chi^2$ of the data over the sign-flip realizations, $(\chi^2_q-\langle\chi^2_q\rangle_r)/\sigma_r$, where $\langle\chi^2_q\rangle_r$ and $\sigma_r$ are the mean and standard deviation over the realizations. For each harmonic $f_q=q/T_{\rm b}$, $\chi^2_q$ is computed from its 180 coefficients after marginalizing over the coefficients of all the other harmonics. In the first row, the compressed data are marginalized over the source parameters only, and in the second also over the templates of Eq.~\eqref{eq:template}. The harmonics $q=5$ and 10 correspond to one and two cycles per year.}\label{tab:harmonics}
\end{table}

Marginalizing over the templates in Eq.~\eqref{eq:template} removes most of this excess (see the second panel from the left in Fig.~\ref{fig:whitened_z}): the variance of the components of $\vec y$ falls from 7.4 to 1.58, and the excess over the sign-flip realizations drops to 16 standard deviations. The remaining excess is still largest in the harmonics $q=5$ and $ q=10$, for which the $\chi^2$ values are 12 and 9.4 standard deviations above the mean of the sign-flip realizations. Marginalizing over these two harmonics as well lowers the variance to 1.30, compared with $1.03\pm0.04$ for the sign-flip realizations (see the third panel in Fig.~\ref{fig:whitened_z}). Removing these systematic errors comes at a cost in sensitivity, since part of the signal is absorbed together with them. The templates alone reduce the trace of $\mat F$, which measures the total information on the deflection-field coefficients, to 47\% of its initial value. 

After these marginalizations, the remaining excess is a uniform rise of the noise level. The variance of the components of $\vec y$ is $\hat s^2=1.27$ times larger in the data than in the sign-flip realizations, and it is larger in every multipole and in every retained harmonic. Once the data are divided by $\hat s$, the variances of the individual multipoles and harmonics are all consistent with those of the realizations, so that a single factor is sufficient to describe the excess. In contrast, a GWB with a red spectrum, such as that expected from \mbox{SMBHBs}, would raise the variance mostly at $\ell=2$ and at low frequencies.

\begin{figure}[t]
\centering
\includegraphics[width=\columnwidth]{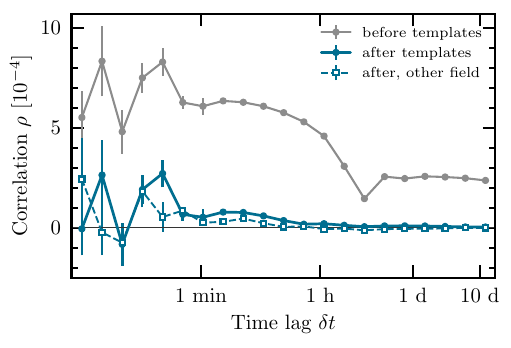}
\caption{Correlation between the residuals of different quasars as a function of their separation in time. We show the correlation coefficient of the normalized residuals of pairs of quasars observed in the same field of view with a time lag between $\delta t/2$ and $\delta t$, before (gray) and after (blue) subtracting the fitted templates of Eq.~\eqref{eq:template}, and after the subtraction for pairs observed in different fields of view (dashed).}
\label{fig:pair_correlation}
\end{figure}

Since the sign flips preserve the noise of each quasar, a ratio $\hat s^2>1$ can only arise from residuals that are correlated across quasars. As shown in Fig.~\ref{fig:pair_correlation}, the templates reduce this correlation by a factor of about eight for time lags of a few minutes, and by more than an order of magnitude for lags of a few hours or more. The remaining correlation is due to variations of the common-mode error within the ten-day bins of Eq.~\eqref{eq:template}. We also tried to replace these with finer bins of 5 and 2.5 days, which lowers $\hat s^2$ from 1.27 to 1.16 and 1.13, respectively. However, finer templates also absorb more of the signal, and the fraction of the trace of $\mat{F}$ that is retained falls from 47\% to 30\% and 22\%. Since this loss of sensitivity outweighs the noise reduction, we keep the ten-day bins and account for the remaining excess with the noise factor $s^2$ of Sec.~\ref{subsec:noise_component}.

\subsection{GWB search}\label{subsec:search}
\begin{figure}[t]
\centering
\includegraphics[width=\columnwidth]{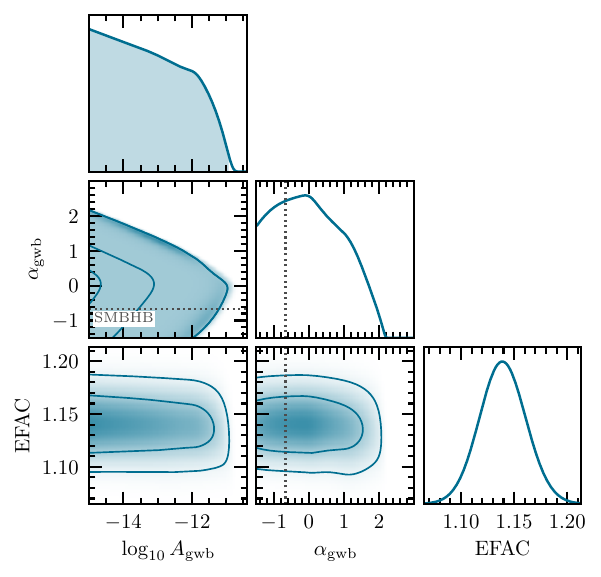}
\caption{Posterior distribution of the power-law parameters $\log_{10}A_{\rm gwb}$ and $\alpha_{\rm gwb}$ and of the noise factor ${\rm EFAC}=s$, for a background with Hellings--Downs correlations and the priors of Table~\ref{tab:priors}. In the two-dimensional panels, the shading shows the posterior density and the contours mark the 68\% and 95\% highest-density regions. In the panel of $A_{\rm gwb}$ and $\alpha_{\rm gwb}$, the posterior is nearly flat at low amplitudes, where the likelihood does not depend on the signal, and the density is slightly higher close to the outer edge. The 68\% region is therefore the area between the outer edge and the inner contour, while the small contour at the lower edge of the prior on $A_{\rm gwb}$ encloses a gap in the 95\% region. In the one-dimensional distribution of $A_{\rm gwb}$, the shaded region lies below the 95\% upper limit on the amplitude marginalized over the slope and the noise factor, which is obtained by reweighting the posterior to a prior uniform in $A_{\rm gwb}$. The dotted lines mark the slope expected for a background from inspiraling supermassive black-hole binaries, $\alpha_{\rm gwb} = -2/3$.}
\label{fig:corner}
\end{figure}

\noindent We now turn to the search for a GWB with a power-law spectrum and with the angular correlations predicted by general relativity, which are the astrometric analog of the Hellings--Downs (HD) correlations~\cite{Hellings:1983fr, Book:2010pf, Mentasti:2025ttn}. We compute the posterior distribution $p(\vec{\theta},s^2|\vec{z})\propto p(\vec{z}|\vec{\theta},s^2)\,\pi(\vec{\theta})\,\pi(s^2)$ using the likelihood of Eq.~\eqref{eq:like_final} and the priors listed in Table~\ref{tab:priors}. Since the power-law model has only three parameters, we evaluate the posterior on a grid, for which a single diagonalization of the whitened signal covariance at each $\alpha_{\rm gwb}$ gives the likelihood for every value of $A_{\rm gwb}$ and $s^2$. The resulting posterior distribution of $A_{\rm gwb}$, $\alpha_{\rm gwb}$ and the noise factor is shown in Fig.~\ref{fig:corner}. The amplitude is not bounded from below, while the noise factor is measured as ${\rm EFAC}=1.14\pm0.04$ at $90\%$ credibility, which corresponds to $s^2=1.30$ and agrees with the variance of the whitened data found in Sec.~\ref{subsec:validation}.

Since the model has only three parameters, we compute the Bayes factor $\mathcal{B}$ between the models with and without a GWB by direct integration of the likelihood on a grid in $A_{\rm gwb}$, $\alpha_{\rm gwb}$ and $s^2$, which we also apply to each of the sign-flip realizations. We find $\ln\mathcal{B}=-1.0$, which means that the data provide no evidence for a GWB. This value is also consistent with those we obtain from the sign-flip realizations, which give a median of $\ln\mathcal{B}=-1.1$, with 18\% of them exceeding the value of the data. In contrast, if we fix $s^2=1$, we obtain $\ln\mathcal{B}=+8.9$ with a preferred index $\alpha_{\rm gwb}=0.9\pm0.3$. This preference is what we expect from the higher noise level alone: sign-flip realizations multiplied by $\hat s=1.13$ and analyzed in the same way give a median of $\ln\mathcal{B}=+6.2$, and 34\% of them exceed the value of the data. Without the free noise factor $s^2$, we would therefore have mistaken the 27\% excess in the noise variance for evidence of a GWB.

\begin{figure*}[th!]
\centering
\includegraphics[width=0.49\textwidth]{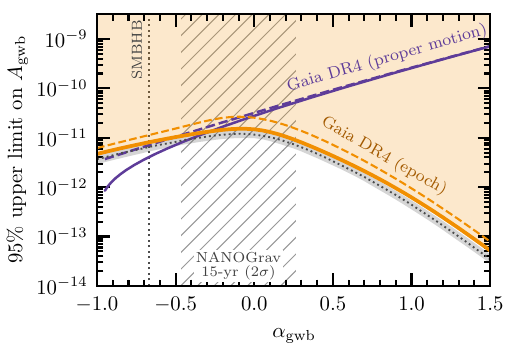}
\includegraphics[width=0.49\textwidth]{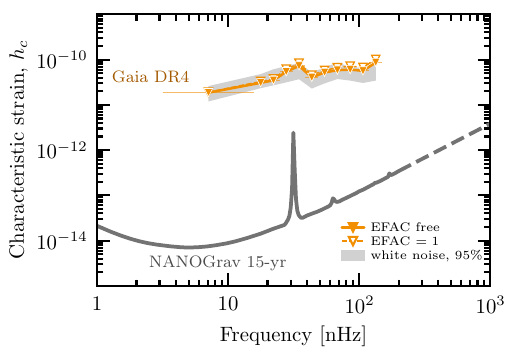}
\caption{\textbf{Left panel}: 95\% upper limits on $A_{\rm gwb}$ as a function of $\alpha_{\rm gwb}$ derived in this work with $s^2$ marginalized (solid orange) and with $s^2=1$ (dashed orange). The dotted gray line and the gray band show the median and the central $68\%$ range of the limits of the $200$ sign-flip realizations with $s^2$ marginalized, which define the expected limit. The purple lines show the limits implied by the proper motions of the Gaia-CRF4 quasars~\cite{gaiacollaboration2026gaiadatarelease4} for a lower integration limit $f_{\min} = 0$\,nHz (solid) and $f_{\min} = 2$\,nHz (dashed). The hatched band shows the $2\sigma$ range of the spectral index measured by NANOGrav~\cite{NANOGrav:2023gor}, while the dotted black line shows the expectation from supermassive black-hole binaries, $\alpha_{\rm gwb} = -2/3$. \textbf{Right panel}: 95\% upper limits on the characteristic strain $h_{c,b}$ in the bands of Sec.~\ref{subsec:gwg_component}, obtained from the joint posterior of all the bands for Hellings--Downs correlations and a prior uniform in $h_{c,b}$, with $s^2$ marginalized (solid orange) and with $s^2=1$, i.e., ${\rm EFAC}=1$ (dashed orange). The limits are plotted at the geometric center of each band, with the lowest band taken to start at $3$\,nHz, and the thin horizontal lines showing the extent of each band, while the band above $150$\,nHz is not shown. The gray band shows the central $95\%$ range of the limits of the sign-flip realizations with $s^2$ marginalized. We obtain it from the limits of the $200$ realizations for each band fitted alone, rescaled by the ratio between the joint and the single-band limits of $23$ realizations. The limits are compared with the sensitivity curve of the NANOGrav 15-yr data set~\cite{NANOGrav:2023ctt} (gray), extrapolated above $200$\,nHz with the white-noise scaling $h_c \propto f^{3/2}$ (dashed gray).}
\label{fig:comparison}
\end{figure*}

We obtain $95\%$ upper limits on $A_{\rm gwb}$ as a function of $\alpha_{\rm gwb}$ by fixing $\alpha_{\rm gwb}$, adopting a prior uniform in $A_{\rm gwb}$, and marginalizing over $s^2$. Since only two parameters remain in this analysis, we again evaluate the posterior on a grid. The results are shown in the left panel of Fig.~\ref{fig:comparison}, together with the median and the central $68\%$ range of the limits obtained in the same way from the sign-flip realizations. For the slope expected from \mbox{SMBHBs}, $\alpha_{\rm gwb}=-2/3$, we find
\begin{equation}
    A_{\rm gwb}<8.2\times10^{-12}\qquad(95\%)\,,
    \label{eq:limit}
\end{equation}
which is a factor of about $3400$ above the amplitude measured by PTAs~\cite{NANOGrav:2023gor}.
The observed limit lies a factor of $1.2$ to $1.5$ above the median of those obtained from the sign-flip realizations for every $\alpha_{\rm gwb}$, and the fraction of realizations with upper limits above the data falls from $11\%$ at $\alpha_{\rm gwb}=0.5$ to $3.0\%$ at $\alpha_{\rm gwb}=1.5$. This indicates that the residual error is not exactly white, and that it affects the bluest spectra the most. Finally, marginalizing over the spectral index with the prior of Table~\ref{tab:priors} gives $A_{\rm gwb}<1.2\times10^{-11}$.

In the same figure, we compare our upper limits with those implied by the proper motions of the Gaia-CRF4 quasars~\cite{gaiacollaboration2026gaiadatarelease4}. In that analysis, the proper motions were used to constrain the response-weighted energy density of the background, which is defined as
\begin{equation}
    h^2\,\bar\Omega_{\rm GW} \equiv h^2 \int_{f_{\min}}^{f_{\max}} \frac{df}{f}\, R(f)\, \Omega_{\rm GW}(f) \le 0.0073 \,,
    \label{eq:crf4_bound}
\end{equation}
where $h = H_0/(70\,{\rm km\,s^{-1}\,Mpc^{-1}})$ and
\begin{equation}\label{eq:astro_fraction}
    R(f) = D^2(\pi f T) \,, \qquad D(u) = \frac{3\,(\sin u - u\cos u)}{u^3} \,,
\end{equation}
is the fraction of the astrometric effect of a GW at frequency $f$ that contributes to proper motions, fitted over the time span $T = 5.28$\,yr. The upper integration limit is set to $f_{\max}=6.0$\,nHz, since the expression for $R(f)$ given in Eq.~\eqref{eq:astro_fraction} only holds for $f\lesssim 1/T$. The lower limit is less well-defined, since proper motions respond to GWs down to the Hubble frequency, whereas the standard expressions for the astrometric deflection assume GW periods much shorter than the look-back time to the quasars, and Ref.~\cite{gaiacollaboration2026gaiadatarelease4} leaves $f_{\min}$ unspecified. We set $f_{\min} = 0$ ($2$\,nHz) to obtain the solid (dashed) purple line in Fig.~\ref{fig:comparison}. We find that the epoch astrometry provides the stronger constraint for $\alpha_{\rm gwb}>-0.3$ ($-0.5$) with $s^2$ marginalized, and for $\alpha_{\rm gwb}\gtrsim0$ with $s^2=1$, while for $\alpha_{\rm gwb}=-2/3$ the proper motions remain more constraining by a factor of $2.0$ ($1.1$).

Finally, we consider the free-spectrum model of Sec.~\ref{subsec:gwg_component}, in which the strain in each of the twelve frequency bands is an independent parameter and the angular correlations are fixed to HD. With $s^2$ allowed to float, the posterior of the strain extends to the lower edge of the prior in every band below $150$\,nHz, which is consistent with no evidence for a signal. The only feature is a peak at $h_{c,b}\simeq5$--$10\times10^{-11}$ in the band between $120$ and $150$\,nHz, where the upper limit is also higher than in all but one of the $200$ sign-flip realizations. We attribute this feature to the residual systematic errors discussed below. We also repeated this analysis with the angular power $C^X_\ell$ of each type and multipole left free and common to all the bands. With $s^2$ free, the posteriors of the $C^X_\ell$ are dominated by their priors, while the upper limits on the strain of each band change by less than a factor of two, so that we do not consider this model further.

The $95\%$ upper limits on the strain of each band are shown in the right panel of Fig.~\ref{fig:comparison}, where we also compare them with the sensitivity of the NANOGrav 15-yr data set~\cite{NANOGrav:2023ctt}. For this model we sample the posterior with the affine-invariant ensemble sampler \texttt{emcee}~\citep{ForemanMackey2013}, running $48$ walkers for $8000$ steps, which corresponds to about $110$ autocorrelation times. With $s^2$ marginalized, the lowest band gives $h_{c,b}<1.9\times10^{-11}$, while the ten logarithmic bands between $16$ and $150$\,nHz give limits between $3.1\times10^{-11}$ and $8.6\times10^{-11}$, which rise by up to $19\%$ for $s^2=1$. 

Over the logarithmic bands, the expected limit rises by a factor of $1.4$ between the first and the last band, which is less than the factor of $2.7$ implied by the scaling $h_c\propto f^{1/2}$, since Eq.~\eqref{eq:psd} implies this scaling only for bands of fixed width. For a band that contains $N\propto\Delta f\,T$ independent modes, the limit on the variance of each mode decreases as $N^{-1/2}$ in the weak-signal regime, so that $h_c\propto f^{1/2}\Delta f^{-1/4}$. For bands of equal logarithmic width this becomes $h_c\propto f^{1/4}$, which predicts a factor of $1.7$, close to that of the expected limits. 

The limits lie within the central $95\%$ range of those obtained from the sign-flip realizations in every band except that between $120$ and $150$\,nHz, where the limit exceeds the median of the realizations by a factor of $1.8$. The next largest deviation is in the band between $31$ and $39$\,nHz, which contains the frequency of one cycle per year. Here the limit exceeds the median by a factor of $1.4$, and $10.5\%$ of the realizations give a higher one.
These are also the bands in which we expect the residual systematic errors to contribute the most: the former is constrained only through aliasing, while the latter contains the frequency at which the common-mode error is largest (Table~\ref{tab:harmonics}).
Finally, our limits are more than three orders of magnitude above the PTA sensitivity between $10$ and $20$\,nHz. However, they rise only as $f^{1/2}$ or more slowly, while the PTA sensitivity rises as $f^{3/2}$, so that the gap narrows to a factor of $400$ to $450$ between $100$ and $150$\,nHz.

\section{Conclusions}\label{sec:conclusions}
\noindent We have performed the first search for a GWB using time-resolved astrometric data. Specifically, we have analyzed the epoch astrometry of $1.67$ million quasars of Gaia DR4 with the pipeline developed in Ref.~\cite{methods_paper}, which compresses the $1.2\times10^8$ transits onto a basis of vector spherical harmonics and Fourier modes, while marginalizing over the astrometric parameters of each source and over a phenomenological model of the attitude, calibration, and global errors.

Finding no evidence for a GWB, we have constrained its spectrum between $1/T\simeq6$\,nHz and $150$\,nHz, extending astrometric constraints above the $f\lesssim1/T$ band accessible to quasar proper motions. In bands of equal logarithmic width, the $95\%$ upper limits on the characteristic strain range from $3.1\times10^{-11}$ at $18$\,nHz to $8.6\times10^{-11}$ at $134$\,nHz. For a power-law spectrum with the slope expected from \mbox{SMBHBs}, $\alpha_{\rm gwb}=-2/3$, we find $A_{\rm gwb}<8.2\times10^{-12}$ at $95\%$ credibility, while for $\alpha_{\rm gwb}\gtrsim-0.3$ our limits are tighter than those implied by the Gaia-CRF4 quasar proper motions.

We have also shown that systematic errors significantly reduce our search sensitivity. The residuals of different quasars share an along-scan error, which we attribute to the satellite's attitude and calibration. After marginalizing over the six astrometric parameters of each source, this error increases the variance of the compressed data to about seven times the noise variance. Marginalizing over templates in the spin phase and over the harmonics at one and two cycles per year removes most of it, but increases the expected limits by almost a factor of three and leaves a $27\%$ excess in the noise variance.
Sign-flip realizations were essential to identify and quantify these errors, since they provide the noise distribution of every statistic directly from the data. An explicit marginalization over the attitude and calibration parameters of AGIS, which is computationally expensive, could recover part of the lost sensitivity, and we leave it for future work.

While these constraints are currently several orders of magnitude weaker than those from PTAs, they degrade more slowly with frequency than the PTA sensitivity, which scales as $h_c\propto f^{3/2}$, so that the gap between the two probes narrows at higher frequencies. Larger samples, such as the epoch astrometry of stars, better control of systematic errors, and future astrometric missions will narrow this gap further, potentially providing a complementary probe of the low-frequency GW spectrum with systematic errors that are independent of those of PTAs.

This work also provides the first fully Bayesian search for a GWB in time-resolved astrometric data. The likelihood used in this work borrows much of the machinery of PTA analyses, and it could be combined with PTA likelihoods into a joint analysis, in which the correlations between pulsar redshifts and astrometric deflections enter as off-diagonal blocks of the GWB covariance. Our analysis thus provides a proof of concept for joint PTA and astrometric analyses of low-frequency GW signals.

\vspace{3.5pt}
\noindent\emph{Acknowledgments:} PBN, AM, and DW acknowledge support from a Royal Society University Research Fellowship (URF-R1-251896). GM acknowledges support from the ANR grant AAPG2024 PRC - GalaxyFIT.  This work has made use of data from the European Space Agency (ESA) mission {\it Gaia} (\url{https://www.cosmos.esa.int/gaia}), processed by the {\it Gaia} Data Processing and Analysis Consortium (DPAC, \url{https://www.cosmos.esa.int/web/gaia/dpac/consortium}). Funding for the DPAC has been provided by national institutions, in particular the institutions participating in the {\it Gaia} Multilateral Agreement. The authors acknowledge the use of Claude Opus 5.5 and 5.6 (Anthropic) during the preparation of this manuscript to assist with verifying analytical calculations, developing and validating analysis software, generating figure plotting scripts, and editing draft text. All AI-assisted code, calculations, visualizations, and text were thoroughly reviewed, tested, and verified by the authors, who take full responsibility for the scientific content and accuracy of the final manuscript. 

\bibliographystyle{utphys}
\bibliography{ref}
\end{document}